\documentclass[journal]{IEEEtran}
\usepackage{amsmath,amsfonts}
\usepackage{algorithmic}
\usepackage{array}
\usepackage{textcomp}
\usepackage{stfloats}
\usepackage{url}
\usepackage{verbatim}
\usepackage{graphicx}
\usepackage{amsthm}
\usepackage{amssymb}
\usepackage{float}
\usepackage{subcaption}

\newtheorem{theorem}{Theorem}

\newtheorem{lemma}{Lemma}

\newtheorem{statement}{Statement}

\newtheorem{definition}{Definition}

\def\BibTeX{{\rm B\kern-.05em{\sc i\kern-.025em b}\kern-.08em
    T\kern-.1667em\lower.7ex\hbox{E}\kern-.125emX}}
\usepackage{balance}

\begin{document}

\title{Combining multiple and maximal firing strategies to speed-up simulation of place-transition nets in computing and AI}
\author{Dmitry Zaitsev
\IEEEmembership{Senior Member, IEEE}
\thanks{The author is with the School of Computing, University of Derby, Derby DE22 1GB, UK (e-mail: d.zaitsev@derby.ac.uk). This work has been submitted to the IEEE for possible publication. Copyright may be transferred without notice, after which this version may no longer be accessible. }}

\markboth{Preprint}
{Dmitry Zaitsev: Combining multiple and maximal firing strategies to speed-up simulation of place-transition nets in computing and AI}

\maketitle

\begin{abstract}
Place-transition nets (PTNs) have become widespread as a graphical language for concurrent programming, especially for embedded applications, and also as models of machine-learning processes in AI, which creates a demand for fast simulation methods on MCPUs, GPUs, microcontrollers, and FPGAs. We introduce the concept of PTN invariance with respect to their execution and establish invariance for a series of models in computing and AI. We specify the optimal simulation task and propose quasi-optimal solutions to it. For the combined multiple (Sleptsov) and maximal (Salwicki) firing strategy (Sleptsov–Salwicki), we propose an incremental algorithm of linear time complexity, which yields a considerable speed-up of computations (up to several thousand times), as confirmed by benchmarks. The influence of parallel processing, with OpenMP on MCPUs and with CUDA on GPUs, has been investigated, revealing an additional speed-up of 5–10 times.
\end{abstract}

\begin{IEEEkeywords}
Place-transition net, multiple firing strategy, maximal firing strategy, fast simulation, computing, AI
\end{IEEEkeywords}

\section{Introduction}

\IEEEPARstart{P}{lace-transition nets} (PTNs), widely known as Petri nets \cite{petri}, have been employed, for more than six decades, for system modeling and verification in manifold application domains \cite{peterson, murata, reisig, diaz} such as automated manufacture, communication, transportation, concurrent computations, and others.

We consider discrete-event systems \cite{des} represented in the form of PTNs \cite{reggie,remiz-reach-des}, emphasizing the process of their fast simulation that, for Turing-complete systems \cite{turing}, represents a computation. Our investigation is motivated by such application domains as concurrent computations and machine learning, where fast simulation or execution of PTNs represents a low-level process to be implemented either as a virtual machine or as dedicated hardware \cite{ieee-rusidi,ta-sn-ml}. 

We call a PTN a \textit{directed bipartite multi-graph} with special names for its nodes -- \textit{places and transitions} -- supplied with a dynamic process (behavior) represented by the \textit{place marking change} as the result of \textit{transition firing}; the place marking specifies the number of dynamic elements -- \textit{tokens} -- situated inside places. A PTN behaves in \textit{discrete time} represented by \textit{steps}; the place marking stays constant during a step and changes in an instant when one step is replaced by another.  

We follow the classification of PTNs presented in \cite{comp-sema} based on the transition firing rule. A \textit{Petri net} \cite{petri} fires one fireable transition at a step in a single copy. A \textit{Sleptsov net} \cite{snrf} fires one fireable transition at a step in the maximal number of copies -- the \textit{multiple firing strategy}. A \textit{Salwicki net} \cite{burkhard} fires a maximal subset of the set of fireable transitions at a step -- the \textit{maximal firing strategy}; maximality is defined by the condition that adding one more fireable transition leads to obtaining an invalid marking (with zero components). A \textit{Sleptsov-Salwicki net} fires a maximal sub-multiset of the fireable transition multiset, with each transition firing in the maximal number of copies; it represents a combination of the multiple and the maximal firing strategies. A transition to fire, as well as a set or multiset of transitions, is chosen in a nondeterministic way. 

Recently, we have focused on concurrent computation with Sleptsov nets \cite{snrf,sn-ide-vm,sn-gpu-vm} for HPC and embedded applications \cite{ieee-rusidi} since it provides an exponential speed-up with respect to widely known Petri nets. However, \textit{the maximal firing strategy of Salwicki looks attractive for gaining an additional speed-up by firing a few fireable transitions at the same step, which constitutes the research focus of the present paper.}

Actually, we consider the more general task of the \textit{simulation (computation) invariance} with respect to the choice of transitions to fire at a step. The invariance is considered with respect to the marking of dedicated places when the net completes its simulation (halts). Since the \textit{optimization task} of firing a maximal number of transition copies at a step is hard, we consider the closest Sleptsov-Salwicki transition firing rule, proving its \textit{linear complexity} in the number of fireable transitions at a step. 

\begin{figure}[!t]
\begin{center}
\begin{subfigure}[h]{0.22\textwidth}\centering{{\includegraphics[width=0.9\textwidth]{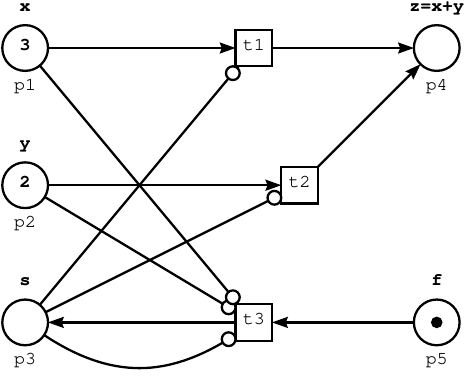}}} 
\caption{ADD;}
\label{fig:mod-add}
\end{subfigure}
\begin{subfigure}[h]{0.22\textwidth}\centering{{\includegraphics[width=0.9\textwidth]{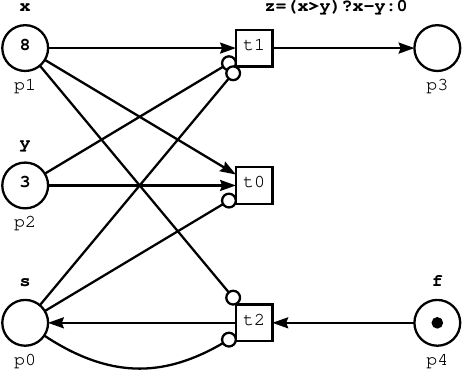}}} 
\caption{SUB;}
\label{fig:mod-sub}
\end{subfigure}
\begin{subfigure}[h]{0.22\textwidth}\centering{{\includegraphics[width=0.9\textwidth]{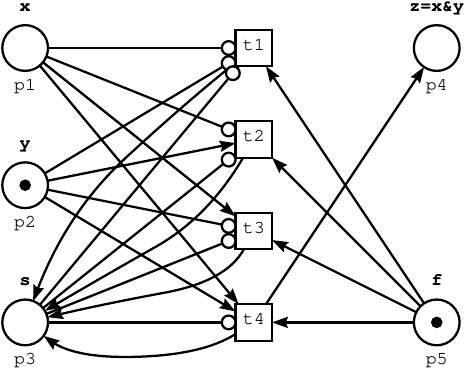}}} 
\caption{AND;}
\label{fig:mod-and}
\end{subfigure}
\begin{subfigure}[h]{0.22\textwidth}\centering{{\includegraphics[width=0.9\textwidth]{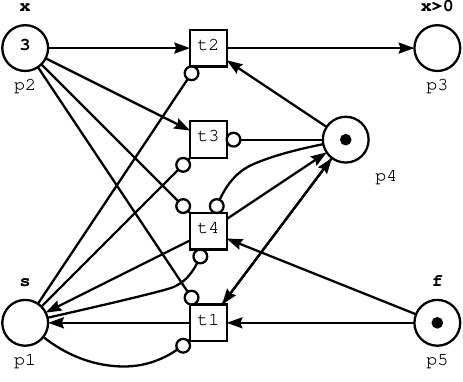}}} 
\caption{GT0.}
\label{fig:mod-gt0}
\end{subfigure}
\caption{Examples of PTN modules for (a) addition -- ADD, (b) subtraction -- SUB, (c) conjunction -- AND, and comparison -- GT0.}
\label{fig:mod}
\end{center}
\end{figure}

In the present paper, we focus on the invariance of PTNs in concurrent computations and Machine Learning (ML). We rigorously prove the invariance of computations on a special structural class of PTNs specified via the rules of their composition using modules (Fig.~\ref{fig:mod}) with transition substitution. Then, we establish the invariance of basic prospective ML models: artificial neural networks, spiking neural networks, and Tsetlin machine networks. In a similar way, the invariance with respect to the simulation result can be proven for other classes of PTNs. 

Benchmarks of simulators implemented on MCPUs and GPUs confirm theoretical evaluations of speed-up, approaching 0.7–0.9 times the number of fireable transitions (parallel processes), which means rather huge magnitudes for massively parallel computations. For instance, with 4096 parallel processes, we obtain speed-up of about 3800–3900 times. For practical applications, it means a qualitative breakthrough. For instance, for ML, it opens prospects for online learning, for example, from a human driver or pilot, with low energy consumption.

\section{Basic definitions}

\noindent As observed by many researchers, a change in the firing strategy leads to a considerable change in the net behavior. For instance, either the Sleptsov rule or the Salwicki rule makes a net Turing-complete \cite{sntc,burkhard}. Since we are interested in the practical application of PTNs as a graphical language for concurrent programming, we employ inhibitor \cite{agerwala} arcs, convenient for practical programming and available in the modeling system Tina \cite{tina}, which we use as an IDE and a toolset for concurrent program verification. Priority arcs of Hack implemented in Tina bring additional advantages, though we prefer to avoid them or have them transformed into inhibitor arcs \cite{hack,comp-sema}, especially taking into consideration a prospective asynchronous stepless semantics for PTNs \cite{ptn-sem}. 

We define a \textit{place-transition net} (PTN) as a tuple $N=(P,T,F,W,\mu)$, where $P$ is a set of vertices called places and depicted as circles, and $T$ is a set of vertices called transitions and depicted as squares, with the vertices connected by arcs $F \subseteq P \times T \cup P \times T$ having multiplicities specified by the mapping $W \rightarrow Z^{\geq 0}$.  

We define the \textit{firing multiplicity of an incoming arc} $(p,t) \in F$ of a transition as

\begin{equation}\label{eq:cpt}
c(p,t)=\left\{ \begin{array}{rcl}
\mu(p) \div w(p,t) & for & w(p,t)>0 \\ 
\infty & for & w(p,t)=0 \wedge \mu(p)=0 \\
0 & for & w(p,t)=0 \wedge \mu(p)>0
\end{array}\right.
\end{equation}

We define the \textit{firing multiplicity of a transition} $t \in T$ as

\begin{equation}\label{eq:ct}
c(t)=\min_{p \in P,(p,t) \in F} c(p,t).
\end{equation}

We denote the \textit{set of fireable transitions} by

\begin{equation}\label{eq:e}
E=\{t~|~c(t)>0\}
\end{equation}

The \textit{Sleptsov-Salwicki (SW) transition firing rule} requires a maximal subset of fireable transitions $E' \subseteq E$ to fire at a step, with each transition $t \in F$ firing with its (maximal) firing multiplicity $c(t)$. Maximality means that adding one more fireable transition (with its maximal firing multiplicity) will lead us to an invalid intermediate marking (with negative components) after applying changes for incoming arcs. We denote this \textit{intermediate marking} in a symbolic way by $\mu(p)^{\tau+0.5}, ~p \in P$. Due to the possibility of the existence of a few maximal subsets, the net behavior remains nondeterministic. 

At a step, any maximal subset $E'$ of fireable transitions \textit{fires}, changing the marking as follows:

\begin{gather}\label{eq:nxmu}
\mu(p)^{\tau+1}=\mu(p)^{\tau+0.5} + \sum_{t \in E', (t,p) \in F} c(t) \cdot w(t,p),\\
\mu(p)^{\tau+0.5}=\mu(p)^\tau - \sum_{t \in E', (p,t) \in F, W(p,t)>0} c(t) \cdot w(p,t),\\
\mu(p)^{\tau+0.5} \geq 0, ~p \in P.
\end{gather}

Given a definite enumeration of places, it is convenient to consider a marking as a vector $\bar{\mu}$ and introduce vectors corresponding to the marking change caused by the incoming and outgoing arcs of transitions, respectively, as

\begin{gather}\label{eq:tvec}
\bar{t}^{-}=(w^{-}_i),~\bar{t}^{+}=(w^{+}_i),~0 \leq i \le |P|,\\
w^{-}_i = \left\{ \begin{array}{rcl}
w(p_i,t) & for & (p_i,t) \in F \\ 
0 & for & (p_i,t) \notin F 
\end{array}\right. \\
w^{+}_i = \left\{ \begin{array}{rcl}
w(t,p_i) & for & (t,p_i) \in F \\ 
0 & for & (t,p_i) \notin F 
\end{array}\right.
\end{gather}

Then we rewrite equations (\ref{eq:nxmu}) in vector form as

\begin{gather}\label{eq:nxmuvec}
\bar{\mu}^{\tau+1}=\bar{\mu}^{\tau+0.5} + \sum_{t \in E'} c(t) \cdot \bar{t}^{+},\\
\bar{\mu}^{\tau+0.5}=\bar{\mu}^\tau - \sum_{t \in E'} c(t) \cdot \bar{t}^{-}, \label{eq:nxmuvec1}\\
\bar{\mu}^{\tau+0.5} \geq \bar{0}. \label{eq:nxmuvec2}
\end{gather}

A PTN with Sleptsov-Salwicki firing rule we call a Sleptsov-Salwicki net (SWN). Here we define verbally the other nets, classified in \cite{comp-sema}. In a \textit{Petri net} (PN) and a \textit{Sleptsov net} (SN), one of the fireable transitions fires at a step with multiplicity equal to 1 and $c(t)$, respectively. In a \textit{Salwicki net} (WN), a maximal subset of fireable transitions fires at a step, each transition with multiplicity equal to 1. Differences between the classes are well illustrated by reachability graphs in \cite{snrf,comp-sema,ptn-sem}.

Though the Salwicki \cite{burkhard} and Sleptsov \cite{sntc} nets have been proven to be Turing-complete, it is rather convenient to use inhibitor \cite{agerwala} and priority arcs \cite{hack} when composing concurrent programs. From a theoretical point of view, we can translate priority nets into inhibitor nets, following Hack's techniques \cite{hack} further developed in \cite{comp-sema}, and then replace inhibitor arcs with the corresponding subnet for zero-check \cite{burkhard,sntc}, which will lead us to a rather bulky outcome. 

We define \textit{a PTN module} in accordance with \cite{snrf} as a PTN, with specified sets of input $I \subset P$ and output $O \subset P$ places, where $I \cap O = \varnothing$, that represents a clan (functional subnet) \cite{dio-icl}, at least with respect to regular arcs; places $I \cup O$ are called contact places. For the computational aspect, we also consider a dedicated pair of contact places $s$ and $f$, start and finish, to launch the module and observe its completion, respectively. We use these places for the control or data flow composition. In nets without multiple firing (Petri and Salwicki), a direct control flow is applied, represented by the passage of a single token from $s \in I$ to $f \in O$. In nets with the multiple firing strategy (Sleptsov and Sleptsov-Salwicki), we use a reversed control flow with $s \in O$ and $f \in I$; the control flow places are initialized with 1, and a zero marking (a ``hole'') moves forward, which is actually implemented via the backward movement of tokens. The decision is justified in \cite{snrf} by the convenience of using inhibitor arcs to check the control flow ``hole'' because the inhibitor arc does not restrict the firing multiplicity of a transition, yielding infinite firing multiplicity in the case of a successful check according to (\ref{eq:cpt}). 

Examples of modules for addition, subtraction, conjunction, and comparison, as refined from \cite{snrf} by removing priority arcs following \cite{comp-sema}, are shown in Fig.~\ref{fig:mod}. We recommend simulating the operation of the modules in the Tina system's \cite{tina} stepper simulator for the Petri and Sleptsov transition firing rules, choosing various combinations of input data.

\section{Optimal simulation problem}

\subsection{A concept of PTN invariance to execution}

\noindent Here we further develop our concept of functional equivalence of PTNs \cite{seqt} for net simulation, which represents computation for Turing-complete nets. In the previous section, we were considering sets of fireable and firing transitions with the transition firing multiplicity equal to either 1, for Petri and Salwicki nets, or $c(t)$, for Sleptsov and Sleptsov-Salwicki nets. Below, we introduce concepts which use any firing multiplicity in the range from 1 to $c(t)$. Because of this, we use a multiset (bag) \cite{multiset} to specify firing transitions. According to the classification introduced in \cite{comp-sema}, the rule is called the weak Sleptsov-Salwicki rule. 

\begin{definition}\label{def-inv-ex}
A module is called \textit{a computing module} if, for any initial marking of input places, the resulting marking of the output places is the same for any valid transition firing sequence. 

Two computing modules with the same numbers of input and output places and a given one-to-one correspondence between their respective input and output places are called \textit{computationally equivalent} if, for any given values of input places, the results of computation obtained in the output places coincide.

A module is \textit{invariant to execution} (transition firing rule and trajectory) if it is equivalent to itself under any choice of a valid firing sub-multiset of the fireable transition multiset at a step. 
\end{definition}

Actually, it is a challenge to use the wide freedom of choice efficiently to speed up simulation (computation), because the multiset choice is an even more complex task than the set choice, which results in high time complexity of a step. In the sequel, we use the definition and proof of invariance to execution of certain classes of PTNs for finding computationally efficient solutions based on the SW rule. We prefer considering solutions of at most linear complexity in the number of fireable transitions at a step.

\subsection{Optimization task} 

Among the most useful general criteria, we mention the minimization of the total execution time required to achieve the final result, and energy saving. Sometimes they are contradictory, for instance, when using the maximal available resources for parallel and distributed computations to achieve the minimal time. Besides, it is rather difficult to obtain standard optimization tasks using general criteria. Also, maximality in the sense of the Salwicki rule looks rather difficult to express. Thus, we offer a certain compromise between simplicity and usefulness. Considering a sequence of steps in a single optimization task represents a challenge. In view of the general criteria, we pursue a more modest goal of firing the maximal number of either transitions or instances of transitions at a step. That leads us to the following optimization tasks in the form of Integer Linear Programming (ILP) problems \cite{ilp}.

For a given set of fireable transitions $E$ at a step, we introduce the following variables (\ref{eq:constr1}), which represent the number of firing instances of transitions. 

\begin{equation}\label{eq:constr1}
0 \leq x_t \leq c(t),~t \in E.
\end{equation}

Based on the next marking equation (\ref{eq:nxmu}), we obtain a system of inequalities as the constraints of the optimization task

\begin{equation}\label{eq:constr2}
\bar{\mu} - \sum_{t \in E} x_t \cdot \bar{t}^{-} \geq \bar{0}.
\end{equation}

And we maximize the total number of instances of transitions firing at a step using the following criteria:

\begin{equation}\label{eq:criter1} 
\sum_{t \in E} x_t \rightarrow \max,\\
\end{equation}

The task (\ref{eq:constr1}), (\ref{eq:constr2}), (\ref{eq:criter1}) represents an ILP problem \cite{ilp} known to be asymptotically exponential (in $|E|$). Thus, applying it seems rather impractical. 

\begin{statement}
Criterion (\ref{eq:criter1}) yields a maximal sub-multiset of fireable transitions (for a weak SWN).
\end{statement}

To prove the statement, suppose the subset is not maximal. Then there is a transition that can be added to obtain a valid subset. That will increase the sum within the criterion, which contradicts the optimality of the solution. 

To simplify the choice and use a set instead of a multiset, we require firing a transition either in one instance (for WN) or in the number of instances corresponding to the transition firing multiplicity $c(t)$ (for SWN), supposing $x_t=c(t)\cdot z_t$ and optimizing with respect to the variables $z_t \in \{0,1\},~t \in E$. Having a narrower binary range does not influence the total exponential upper bound for the time complexity. In the next section, we compose linear-time-complexity algorithms, which create a (random) maximal transition firing set that, supplied with a greedy strategy, somehow corresponds to criterion (\ref{eq:criter1}).

\section{Simulating SWNs}\label{lab:sim-swn}

\noindent Our goal is to fire the maximal number of transitions at a step so as not to waste the transition firing multiplicity computation results, and to do it at the lowest time complexity cost, at most linear in the number of fireable transitions at a step. This means that we focus on the Sleptsov-Salwicki rule, which combines the multiple and maximal firing strategies to speed up simulation of place-transition nets, as the most promising variant for fast simulation, because it allows us to fire the maximal number of transitions (approaching the maximal number of transition instances) in a single step as compared to Petri, Salwicki, and Sleptsov nets \cite{comp-sema}.

\subsection{Overview of approaches to fast simulation of PTNs}

Following the definitions of an SWN and its dynamics, we formulate the following basic stages of implementing a step:

\begin{enumerate}
\item Calculate the firing multiplicities of arcs according to (\ref{eq:cpt}).
\item Calculate the firing multiplicities of transitions according to (\ref{eq:ct}).
\item Choose the firing transition set according to (\ref{eq:e}).
\item Fire the chosen firing transition set, computing the next marking according to (\ref{eq:nxmu}). 
\end{enumerate}

Having a certain enumeration of places and transitions, we prefer the matrix representation of an SWN using two matrices $B$ and $D$ to represent the incoming and outgoing arcs of transitions, respectively, and their multiplicities; and a vector $\bar{\mu}$ to represent the current marking. We suppose that $|P|=m$ and $|T|=n$, considering $B$ and $D$ as $m \times n$ matrices, and $\bar{\mu}$ as an $m-$vector. It is convenient to represent fireable and firing sets of transitions as multisets using $n-$vectors of integer numbers.  

\begin{gather}
b_{i,j}=\left\{ \begin{array}{ll}
0,&(p_i,t_j) \notin F, \\
-1,&(p_i,t_j) \in F,~W(p_i,t_j)=-1, \\
W(p_i,t_j),&(p_i,t_j) \in F,~W(p_i,t_j)>0.
\end{array}\right. 
\\
d_{i,j}=\left\{ \begin{array}{ll}
0,&(t_j,p_i) \notin F, \\
W(t_j,p_i),&(t_j,p_i) \in F.
\end{array}\right.
\\
e_{j}=\left\{ \begin{array}{ll}
0,&c(t_j)=0, \\
c(t_j),&c(t_j)>0.
\end{array}\right.
\\
e'_{j}=\left\{ \begin{array}{ll}
0,&t_j \notin E', \\
c(t_j),&t_j \in E'.
\end{array}\right.
\end{gather}

Actually, we prefer working with sparse matrices, using either the matrix with condensed columns (MCC) \cite{sn-gpu-vm} format or the matrix with condensed rows (MCR) format, depending on which order of processing matrix elements we use. 

The best implementations of SN simulators on GPUs \cite{sn-gpu-vm,sn-ajima} use an $m_{\neq 0} \times n$ matrix of threads, where $m_{\neq 0} \leq m$ represents the maximal number of nonzero elements in a column over $B$ and $D$. Stages 1 and 4 are implemented with constant time complexity, and stage 2 with a time complexity of $O(\log M)$. To process priority arcs \cite{sn-gpu-vm} while avoiding additional stages, we use the preliminary reordering of transitions and the sequential choice of the first fireable transition. The sequential choice complexity at stage 3 was evaluated as $n \div (h+1)$ in \cite{sn-gpu-vm} and reduced to $\log (n \div (h+1))$ in \cite{sn-ajima} because of the introduction of a reduction in sequential choice, where $h$ is the number of fireable transitions at a step. Thus, the fireable transition choice represents the bottleneck of the algorithm; besides, it is difficult to implement its reduction \cite{sn-ajima} in OpenMP \cite{openmp}. 

In the present paper, we focus on SWNs, promising a considerable speed-up of PTN simulation, especially for massively parallel processing with many independent parallel branches to run simultaneously. This means that, compared to \cite{sn-gpu-vm,sn-ajima}, we fire a few transitions at a step. Sorting fireable transitions by the firing multiplicity yields greedy quasi-optimal solutions with respect to criterion (\ref{eq:criter1}).

\subsection{Composing a maximal transition firing set for SWNs}

When solved by an exhaustive search, the task of choosing an optimal subset for the SW rule has an exponential time complexity $2^{|E|}$. If we create any (random) maximal transition firing set, the task is solved via an incremental approach having linear complexity $O(|E|)$ implemented as $O(n)$ because of the use of an array of the transition firing multiplicities. 

\begin{statement}
The incremental addition of fireable transitions, with rollbacks on faults, yields a maximal transition firing set for an SWN.
 \end{statement}

Actually, we keep decreasing the current marking based on the incoming arcs of fireable transitions $\bar{\mu}=\bar{\mu}-c(t)\cdot \bar{t}^{-}$, adding transitions to the firing set $E'$. When a marking with a negative component is obtained ($\bar{\mu}' \ngeq \bar{0}$), we ignore the corresponding transition, exclude it from $E'$, roll back ($\bar{\mu}=\bar{\mu}+c(t)\cdot \bar{t}^{-}$), and continue until we have checked all the transitions from $E$. Then, we update the obtained marking in accordance with the outgoing arcs of the chosen transitions: 

$$\mu(p)=\mu(p) + \sum_{t \in E', (t,p) \in F} c(t) \cdot w(t,p).$$

\begin{figure}[!t]
\begin{center}
\begin{subfigure}[h]{0.24\textwidth}\centering{{\includegraphics[width=0.9\textwidth]{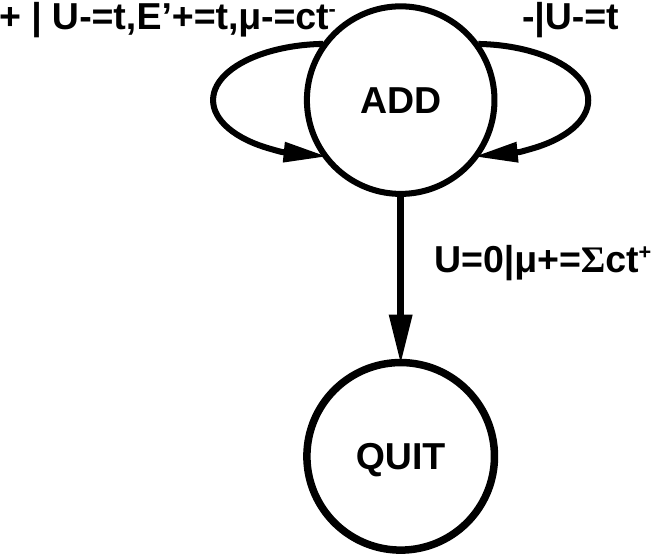}}} 
\caption{try all firable;}
\label{fig:swn-a1}
\end{subfigure}
\begin{subfigure}[h]{0.24\textwidth}\centering{{\includegraphics[width=0.9\textwidth]{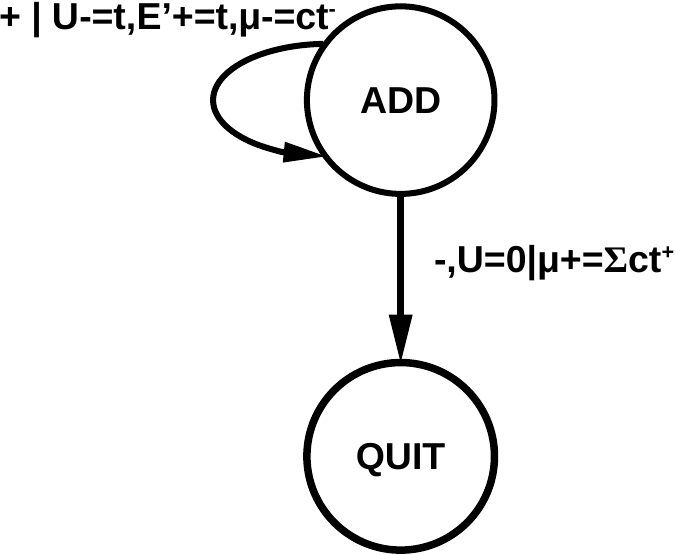}}} 
\caption{until the first fault.}
\label{fig:swn-a1x}
\end{subfigure}
\caption{Linear time complexity algorithms for composing a maximal transition firing set for SWNs. "+" denotes a successful check $\bar{\mu}-c(t)\cdot \bar{t}^{-}\geq \bar{0}$ while "-" denotes an unsuccessful check $\bar{\mu}-c(t)\cdot \bar{t}^{-} \ngeq \bar{0}$.}
\label{fig:swn-lin}
\end{center}
\end{figure}

\noindent Note that the process complies with the SWN definition given by (\ref{eq:nxmuvec})-(\ref{eq:nxmuvec2}). Indeed, it can be proven by contradiction that a maximal set is obtained. Suppose that adding one of the ignored transitions $t \in E \wedge t \notin E'$ makes $E'$ valid. At first, $t$ was ignored when we tried it. Since then, the marking has only decreased. Regardless of the order of inclusion (which does not matter according to the definition), the resulting marking will be invalid. We specify the algorithm with graphs shown in Fig.~\ref{fig:swn-lin}. We denote by $U$ the set of unprocessed transitions with an initial value of $U=E$. The automaton-like notation uses meta-symbols "+" and "-", which represent either success or failure of adding the chosen current transition. For some implementations, for instance on GPUs, a premature exit on the first unsuccessful check (Fig.~\ref{fig:swn-a1x}) would result in better performance of simulation. We compose similar algorithms for a WN, using 1 instead of $c(t) \geq 0$. 

As a heuristic technique for solving the optimization task, specified by (\ref{eq:criter1}), (\ref{eq:constr1}), and (\ref{eq:constr2}), we offer a greedy approach based on choosing the transition having the maximal firing multiplicity, $c(t)$, first. However, it affects the step complexity, which is evaluated as $O(h\cdot \log h)$, taking into consideration quick sorting \cite{ullman} of fireable transitions before their choice.

\section{Invariance to execution of PTN concurrent programs}

\noindent In this section, we prove invariance to execution for PTN (concurrent) programs \cite{snrf} composed of modules -- nets with input and output places, supplied with a pair of start-finish places to control the module operation. A module remains inactive when (a) it has not yet been started, i.e., until the start place is reset; (b) it has finished, i.e., the finish place is reset. Note that, in the case of pipelines, we need to check both places, which is omitted for brevity. 

We require a module to be a functional PTN (clan) \cite{dio-icl} -- each input place does not have incoming arcs and each output place does not have outgoing arcs inside the clan. However, for brevity, we use a relaxed rule, under which only output places do not have outgoing arcs. Note that, by copying data from input places into internal places of a module before the computations start, we can consider only modules which are clans. 

\begin{definition}\label{def:ptn-prog}
The rules of a PTN program module composition are as follows:

\begin{enumerate}
\item Compose in an explicit way a set of modules which implement basic arithmetic and logical operations. 
\item Compose subnets to copy and move the place marking.
\item Introduce abbreviation in the form of dashed and dotted arcs for moving and copying data (marking).
\item Introduce basis operators -- branching and the loop (while).
\item Introduce basis types of composition -- sequential, parallel, and nested.
\end{enumerate}
\end{definition}

Any module obtained from basis modules using this composition technique represents a \textit{PTN program}. Note that, having defined a set of basis modules for arithmetic and logic, we do not restrict this set. Being considered a basis module means that the proof of its invariance has been obtained in an explicit way. 

\begin{theorem}\label{th:ptn-prog-invx}
A PTN program is invariant to execution.
\end{theorem}

The proof of Theorem~\ref{th:ptn-prog-invx} represents a direct conclusion from Definitions~\ref{def-inv-ex} and \ref{def:ptn-prog} and the following Lemmas~\ref{lem:basic}, \ref{lem:cf}, and \ref{lem:sub}.

\subsubsection{Invariance of basis nets -- arithmetic and logic operations}

We prove the invariance of the basis modules considered in \cite{snrf} explicitly for each module. For brevity, here we provide a few example proofs to illustrate the technique. 

\begin{lemma}\label{lem:basic}
The basis modules, CLEAN, MOVE, COPY, NOT, OR, AND, ADD, SUB, GT0, MUL, DIV, are invariant to execution.
\end{lemma}

\textit{Proof.} A general approach is based on an analysis of the module execution process \cite{snrf}. Actually, the invariance is insured by using latches provided by inhibitor (priority) arcs. Basis nets, except for ADD, MUL, and DIV, have transition fireability multisets containing one transition at each step. Thus, the variants of execution represent using different numbers of copies of the same transition. Any number of the transition copies can fire at a step in the range from 1 (PN rule) to $c(t)$ (SN rule), which represents a weak SN rule. Firing a specific number of copies $c'(t)$, $1 \leq c'(t) \leq c(t)$, reduces the fireability multiplicity at the next step by exactly $c'(t)$; the process continues until $c(t)=0$, which enables some other transition because of an inhibitor (or a priority) arc. Thus, the module execution process moves from a latch to the next latch, either in a single step when the SN rule is applied or in $l=c(t)$ steps when the PN rule is applied, or in some $1 \leq l \leq c(t)$ steps when the weak SN rule is applied.

Let us consider GT0 as the most sophisticated module without loops where only one transition is fireable at each step. If $x=0$, $\mu=p_4+p_5$, only $t_1$ is fireable, $c(t_1)=1$; it fires with $c'(t_1)=1$ leading to the final marking $\mu=p_1+p_4$. If $x>0$, $\mu=x\cdot p_2+ p_4+p_5$, only $t_2$ is fireable, $c(t_2)=1$; it fires with $c'(t_2)=1$, yielding $\mu=(x-1)\cdot p_2+ p_3+p_5$. If $x-1>0$, the only fireable transition is $t_3, c(t_3)=x-1$; firing it in $c'(t_3) \leq c(t_3)$ copies, decreases both $\mu(p_2)$ and the next-step firing multiplicity of $t_3$ by $c'(t_3)$: $\mu^{\tau +1}(p_2)=\mu^{\tau}(p_2)-c'^{\tau}(t_3)$, $c^{\tau +1}(t_3)=c^{\tau}(t_3)-c'^{\tau}(t_3)$, which enables no other transition unless $\mu(p_2)=0$. When $\mu(p_2)=0$, which also corresponds to the initial case of $x-1=0$, $\mu=p_3+p_5$, the only fireable transition is $t_4, c(t_4)=1$; firing it with $c'(t_4)=1$, we obtain the final marking $\mu=p_1+p_3+p_4$. Thus, invariant to execution, the module computes $x>0$ in $p_3$. 

Let us consider ADD as a module that has a fireable transition multiset containing a few transitions at a step. There are four variants to consider: $x=0 \wedge y=0$, $x=0 \wedge y>0$, $x>0 \wedge y=0$, $x>0 \wedge y>0$. 

The variants $x=0 \wedge y>0$, $x>0 \wedge y=0$, and $x=0 \wedge y=0$ represent cases with only one fireable transition at a step, for which we refer to the proof pattern considered earlier for the $GT0$ subnet. 

When $x>0 \wedge y>0$, transition $t_1$ is fireable with multiplicity $c(t_1)=x$ and transition $t_2$ is fireable with multiplicity $c(t_2)=y$. Thus, we have a fireable multiset $\{x \cdot t_1+y \cdot t_2\}$ of which any submultiset $\{x' \cdot t_1+y' \cdot t_2\}$, $0\leq x' \leq x$, $0\leq y' \leq y$, $x'>0 \vee y'>0$, can fire at a step. As a result, the marking and the fireable multiset are transformed in the following way: $\mu^{\tau+1}(p_1)=\mu^\tau(p_1)-x'$, $c^{\tau+1}(t_1)=c^\tau(t_1)-x'$, $\mu^{\tau+1}(p_2)=\mu^\tau(p_2)-y'$, $c^{\tau+1}(t_2)=c^\tau(t_2)-y'$. Inductive reasoning on steps leads us to the marking with $\mu(p_1)=0 \wedge \mu(p_2)=0$, at which only transition $t_3$ is fireable with $c(t_3)=1$; it fires, finishing the computations with $\mu=p_3+(x+y)\cdot p_4$. 

Note that for the MUL and DIV modules, either separate proofs can be provided, like in \cite{snrf}, or we can exclude them from the basis set, composing them from other modules.  \qed

\subsubsection{Invariance of control flow net}

At the top level of the hierarchy, we observe a single module of the main program represented with a single transition connected with: (a) the control flow places \textit{s} and \textit{f}; (b) the places storing input and output variables using the abbreviation of dashed arcs. We use textual inscriptions to specify the name of the subnet that substitutes for the transition and the mapping of contact places. 

Substituting transitions with the specified subnets, we continue the process, layer by layer, until we obtain a plain PTN without transition substitution and dashed arcs. A subnet, connecting the start place \textit{s} with the finish place \textit{f}, using the pattern of the reverse control flow we call a \textit{control flow net}. According to the definition (supposing the statement is true for basis modules), each control flow vertex lies on a path from s to f. Composing a module, we use basis modules, well-specified control structures, and rules of their composition. 

The following control structures are considered in \cite{snrf} and represented with the corresponding graphical patterns:

\begin{itemize}
\item a single transition with input and output places;
\item branching (if-then-else or switch-case);
\item a loop (while);
\item a parallel section (par-begin and par-end).
\end{itemize}

\begin{figure}[!t]
\centering
\includegraphics[width=2.5in]{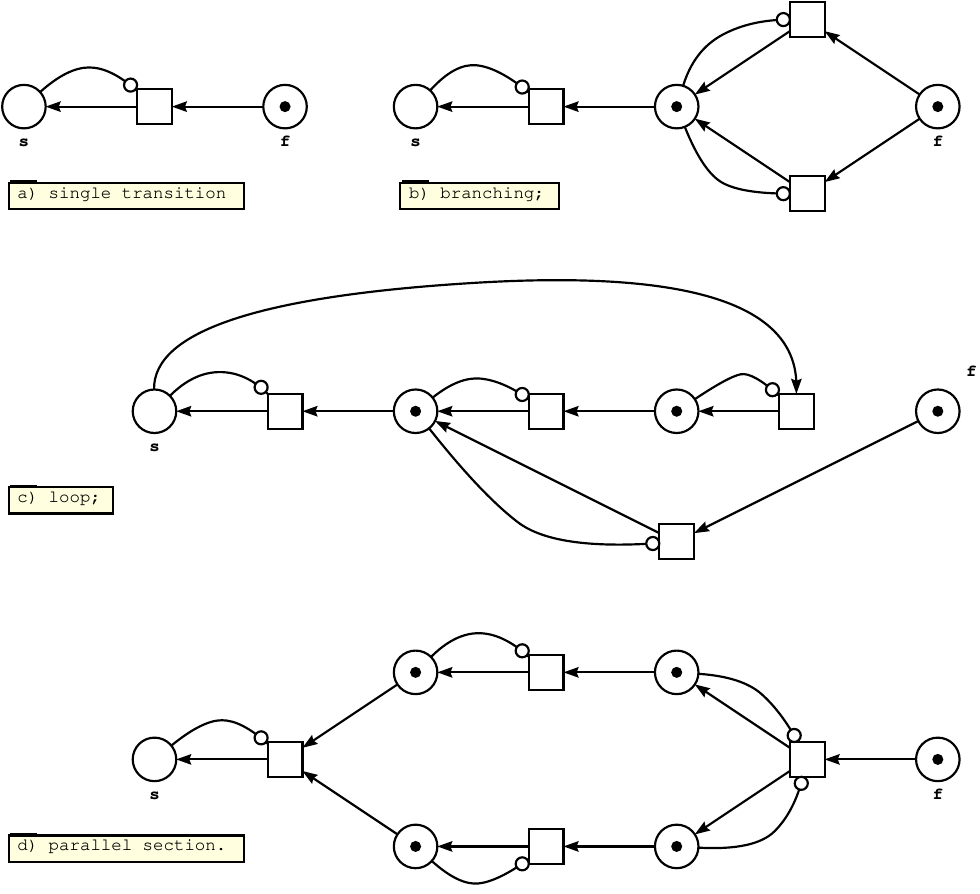}
\caption{Control patterns.}
\label{fig:control_pat}
\end{figure}

To compose a control flow net, the following composition rules are applied to the control structure patterns:

\begin{itemize}
\item sequential -- connect two valid control flow nets by merging the finish place of one net with the start place of the other control flow net;
\item nested -- replace a transition of one control flow net with another control flow net, connecting it via the merging of start and finish places.
\end{itemize}

Note that, besides, each transition can be substituted with a subnet as described in the next subsection. 

\begin{lemma}\label{lem:cf}
A valid control flow net invariant to execution is composed from the control structure patterns using the composition rules.
\end{lemma}

\textit{Proof.} At first, we prove that the obtained net satisfies the control flow characteristic -- each node lies on a path from the start place to the finish place. We will employ the inductive approach. The statement is true for each control structure pattern, which can be checked in an explicit way by describing the pattern using a regular expression extended with parallel composition, denoted as $\alpha$ and $\beta$. Suppose that we continue the composition process and obtain two valid control flow nets $N_1$ and $N_2$. We need to prove that the net obtained at the next step is valid as well. 

For the sequential composition, each node of $N_1$ lies on a path from $s_1$ to $f_1$ and each node of $N_2$ lies on a path from $s_2$ to $f_2$. Since $f_1=s_2$, each node of the resulting net lies on a path from $s_1$ to $f_2$, a definite path can be obtained by appending a path $s_1\alpha f_1$ for $N_1$ to a path $s_2\beta f_2$ for $N_2$, yielding $s_1\alpha s_2\beta f_2$, where the merged place retains its name from the second net.

For the nested composition, suppose we substitute a transition $t$ of $N_1$ with a net $N_2$. Let us denote a valid path of $N_1$ as $s_1 {\alpha}_1 s_t t f_t {\alpha}_2 f_1$ and a valid path of $N_2$ as $s_2 \beta f_2$. Then, for the composed net, the path $s_1 \alpha_1 s_t \beta f_t \alpha_2 f_1$ is valid. Note that when we substitute the first transition of $N_1$, $\alpha_1$ is empty and $s_1=s_t$ with similar remarks applying to the substitution of the last transition and to the case of the only transition, which is both the first and the last. 

By the reverse control flow definition, each transition is fireable in a single copy because of the restricting input place with a single token. Without the use of parallel sections, the obtained net has only one fireable transition at a step, which completes the proof of this case. Let us process the parallel compositions in reverse order. After firing the transition $t_s$, we obtain a hole in each of its output places and $h$ concurrent processes with $h$ fireable transitions at a step until the holes reach the input places of $t_f$. Any nonempty subset of transitions can be chosen at a step. Omitting a fireable transition of some concurrent process at a step, affects neither the current process nor the other processes. Indeed, synchronization with $t_f$ makes the processes which have finished earlier wait until all processes finish. At least one process is advanced by its transition choice at a step and, supposing a finite number of loop passages, we conclude that all the processes complete with the same result as for sequential execution. 

With inductive reasoning on the layers from bottom to top, we complete the proof. \qed

\subsubsection{Invariance of transition substitution}

Substitution of a transition by a module represents the most sophisticated transformation using abbreviations represented by dashed and dotted arcs for copying and moving data. Here we consider dashed arcs only for brevity of the description. The conditions for the transition substitution are the following -- the number of the incoming arcs coincides with the number of the module input places and the number of outgoing arcs coincides with the number of the module output places. The  transition substitution inscription provides: (1) the name or reference to the module that substitutes for the transition; (2) the names or references for the pairs of the module input place and the place connected via an incoming dashed arc; (3) the names or references for the pairs of the module output place and the place connected via an outgoing dashed arc. The compiler-linker of PTNs \cite{sn-ide-vm} uses the corresponding annotations provided in the label of the high-level net transition. 

The transition substitution expansion is represented by the following procedure:

\begin{itemize}
\item insert the net of the mentioned module;
\item insert a parallel section with $ni$ branches, where $ni$ is the number of the module input places, and connect it to $s_t$ and $s_N$;
\item nest into each branch a subnet for copying the corresponding input variable;
\item insert a parallel section with $no$ branches, where $no$ is the number of the module output places, and connect it to $f_N$ and $f_t$;
\item nest into each branch a sequential composition of a subnet for cleaning the corresponding output place and a subnet for moving the marking into the corresponding output place.
\end{itemize}

\begin{figure}[!t]
\begin{center}
\begin{subfigure}[h]{0.13\textwidth}\centering{{\includegraphics[width=0.9\textwidth]{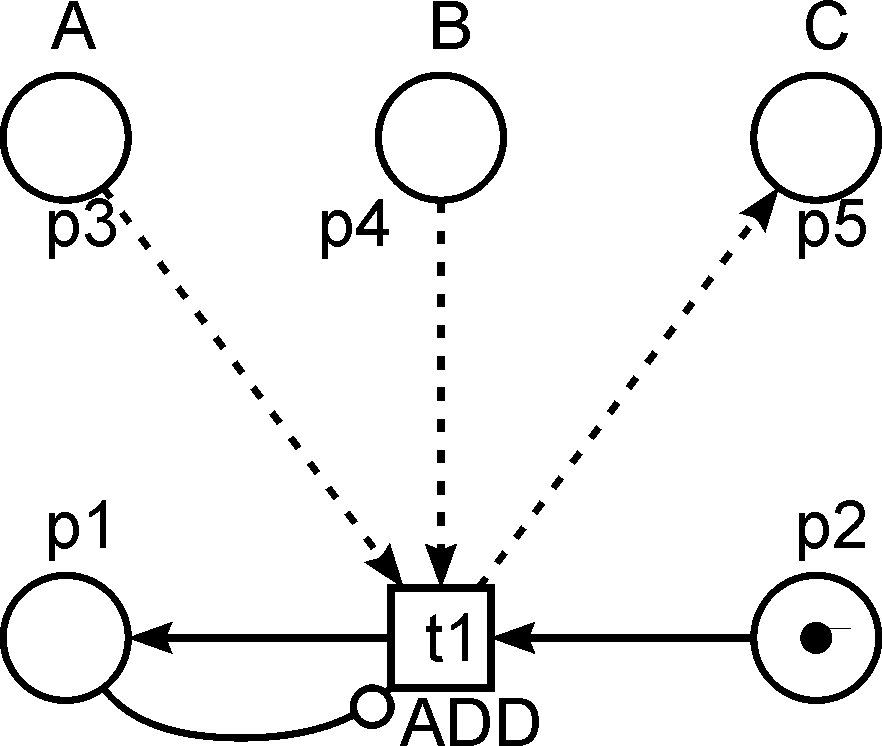}}} 
\caption{transition substitution;}
\label{fig:trs-hsn}
\end{subfigure}
\begin{subfigure}[h]{0.5\textwidth}\centering{{\includegraphics[width=0.95\textwidth]{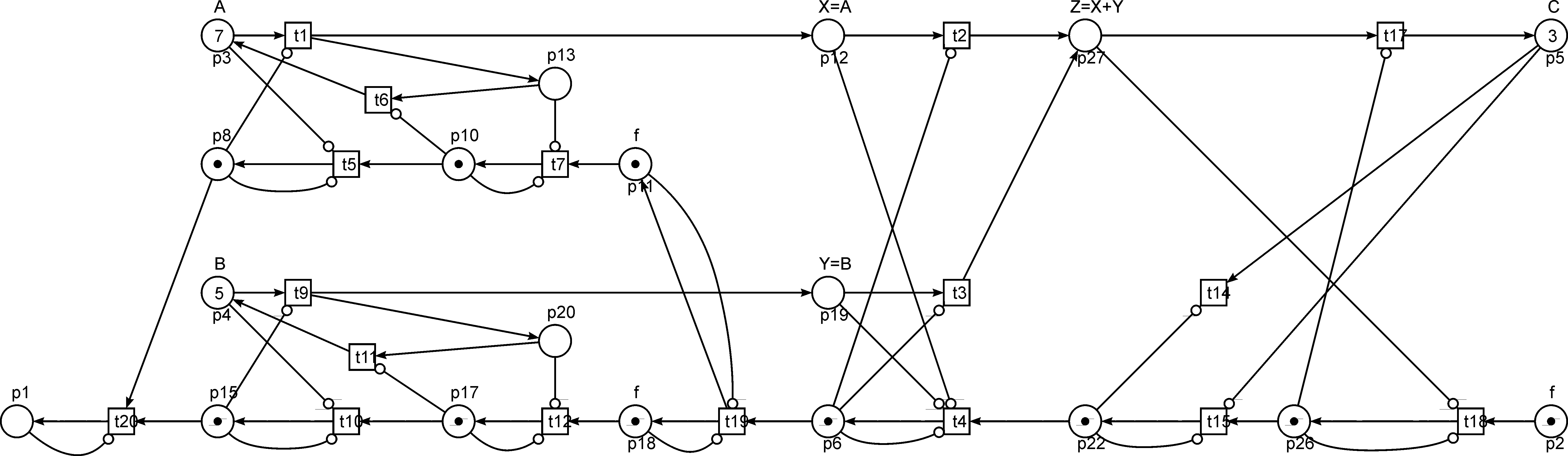}}} 
\caption{generaled low-level net.}
\label{fig:trs-lsn}
\end{subfigure}
\caption{Transition substitution and dashed arc extension; the addition module is inserted from Fig.~\ref{fig:mod-add} surrounded with data copying subnets \cite{snrf}.}
\label{fig:trs-sub}
\end{center}
\end{figure}

An example of the transition substitution is illustrated in Fig.~\ref{fig:trs-sub}.

\begin{lemma}\label{lem:sub}
A valid net invariant to execution is composed from a valid net invariant to execution via its transition substitution by a valid module invariant to execution. 
\end{lemma}

\textit{Proof.} The proof represents a corollary of the described procedure of the transition substitution and the previously established invariance to execution of the sequential and nested compositions mentioned in the procedure with respect to the parallel section, the module net, and the basis modules for copying and assigning values to variables. \qed

Note that parallel execution involves rewriting variables, which implies mutual exclusion, which we resolve using a mutex place for each variable place, thereby defining a critical section for copying a variable or assigning a value to a variable. Since we do not use nested critical sections, the procedure does not create deadlocks.

\section{Invariance to execution of PTN models in AI}

In this section, we consider PTNs which represent ML processes for the AI domain. A brief overview covers a spectrum of trending approaches based on the model type: Artificial Neural Networks (ANNs), Spiking Neural Networks (SNNs), and Tsetlin Machine Networks (TMNs). ANNs are the most widespread and convenient for implementation on a conventional synchronous architecture using MCPU/GPU because of using dense synchronous computations. They are fast and robust but energy-consuming. An SNN represents an asynchronous approach beneficial for energy-saving with information encoded by delay patterns between spikes; in the absence of spikes, the components are idling. TMNs possess advantages of SNNs with binary encoding of positive and negative stimuli; a node (neuron) is represented by a Tsetlin machine -- a combination of an automaton and a system of logical expressions. The advantage of a TMN is the avoidance of computing gradients for the learning feedback. 

\subsection{PTN models of ANN}

We consider PTNs which specify the ML process \cite{ta-sn-ml} since, compared to other available sources, \cite{chan1} the paper contains well-defined composition rules for obtaining a PTN model of an ANN specification together with the ML processes, including ANN training based on the optimization methods. 

For the general ANN composition, given the ANN basic structure description and conventional neuron activation functions, including Sigmoid, Softplus, Bent identity, and other functions, \cite{ta-sn-ml} offers applying the \textit{concurrent PTN program} technique, well studied in the previous section. As a result, an integrated PTN is obtained that contains an ANN, a specification of the loss function, and a loss optimization Sleptsov Net for gradient descent. The following theorem represents a direct conclusion from Theorem~\ref{th:ptn-prog-invx} since the resulting integrated PTN represents a concurrent PTN program. 

\begin{theorem}
An integrated PTN that combines an ANN, a specification of the loss function, and the loss optimization Sleptsov Net for gradient descent \cite{ta-sn-ml} is invariant with respect to execution. 
\end{theorem}

\begin{figure}[!t]
\begin{center}
\includegraphics[width=0.4\textwidth]{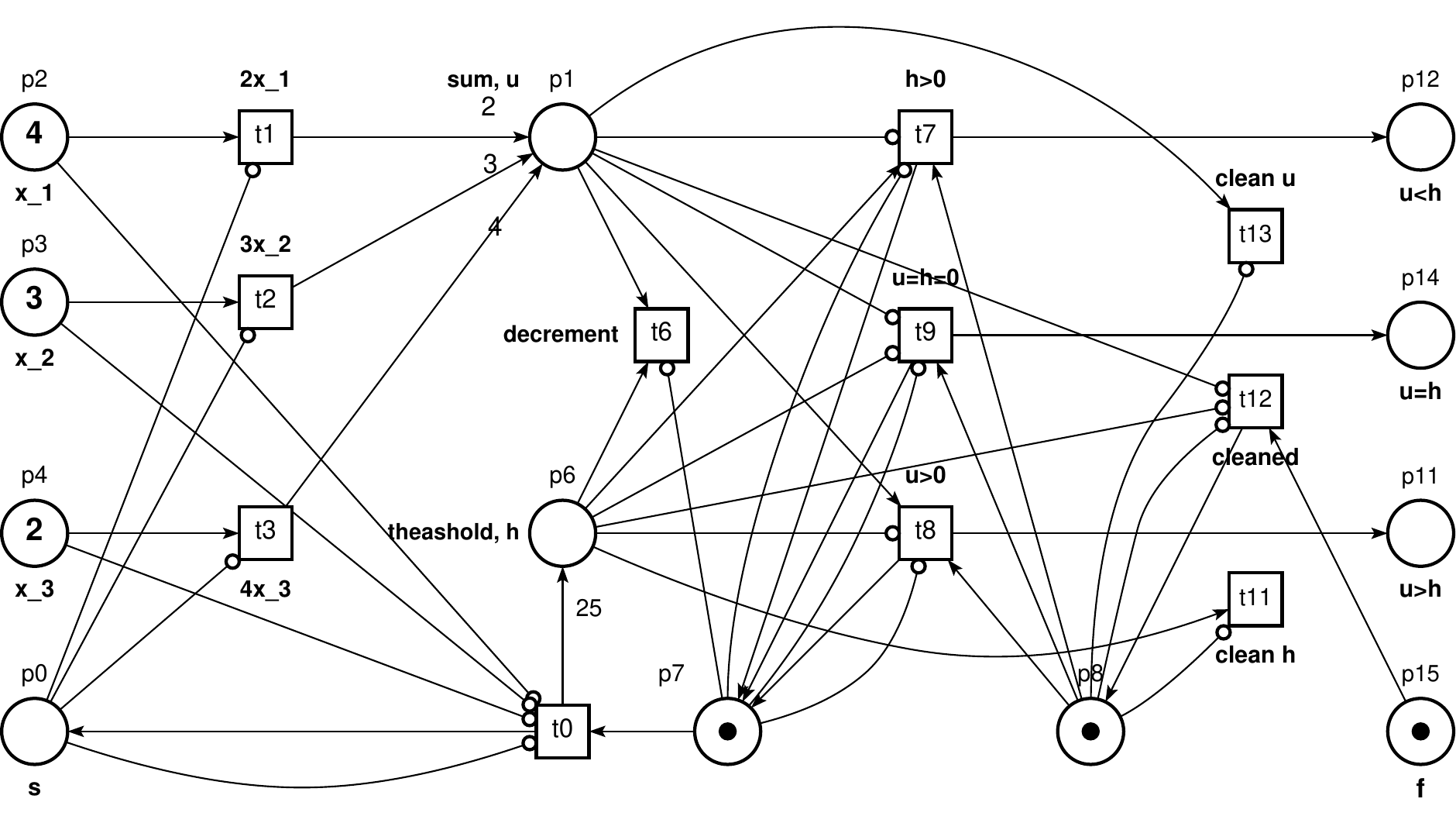}
\caption{Simple neuron PTN model as refined from \cite{ta-sn-ml} adding control flow.}
\label{fig:n1}
\end{center}
\end{figure}

For some specific application cases, in particular within the embedded control domain, including online training, the general integrated PTN is considered rather bulky. For this purpose, \cite{ta-sn-ml} begins with developing simplified models based on the combination of the weighted sum and threshold functions as a neuron model. We refined the final model of a simple neuron \cite{ta-sn-ml} as shown in Fig.~\ref{fig:n1}, adding a reverse control flow of SN. It is considered a basic pattern for further ANN composition. Actually, the net combines the addition and comparison subnets specified in Fig.~\ref{fig:mod}; the rightmost cascade of transitions implements cleaning. The input data weights and threshold are specified as the multiplicities of the corresponding arcs. Thus, the example net implements the following function: $(2x_1+3x_2+4x_3) > 25$. Using the techniques studied in the previous section, we can prove the following theorem.

\begin{theorem}
The neuron model in Fig.~\ref{fig:n1} and the resulting PTN for an ANN, composed according to the patterns of \cite{ta-sn-ml}, are invariant to execution. 
\end{theorem}

\begin{figure*}[!t]
\begin{center}
\includegraphics[width=0.8\textwidth]{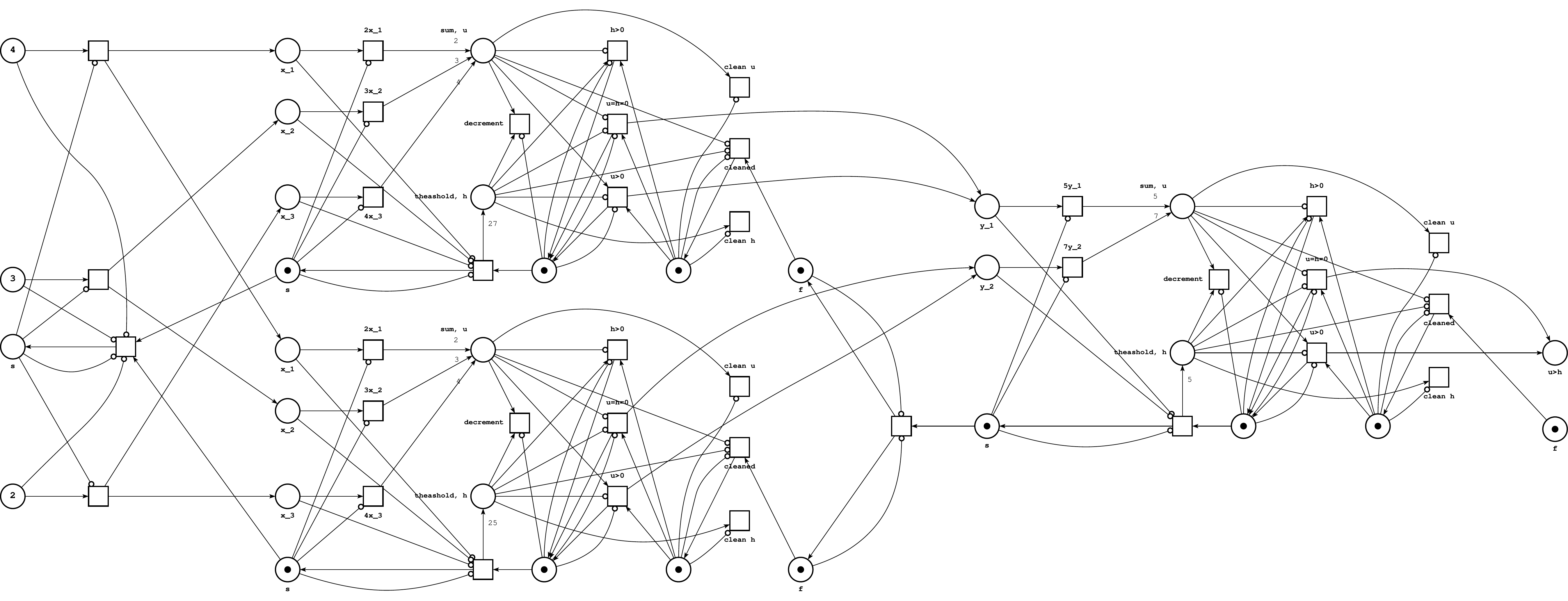}
\caption{Model of ANN with 3 inputs, 2 neurons at the first layer and 1 neuron at the second layer.}
\label{fig:3i2n1n}
\end{center}
\end{figure*}

For the net in Fig.~\ref{fig:n1}, we recommend an inductive proof for any number of inputs. For the ANN PTN composition, we use the patterns \cite{ta-sn-ml} for data connections, supplying the resulting net with the corresponding control flow, composed using parallel composition (Fig.~\ref{fig:control_pat}d) on each layer of neurons. The simplified composition rules we employ omit copying subnets, as shown in Fig.~\ref{fig:3i2n1n}.

A hardware implementation aspect of the approach \cite{ta-sn-ml} was developed in \cite{alex-opaq}, where a subclass of 1-safe PTNs was applied for ANNs split bitwise. However, the model composition technique is not described in the paper but is illustrated with a series of PTN sections having multiple cross-references. That hampers their formal investigation with respect to invariance to execution, especially when working with big PTNs -- the authors refer to a PTN with 8243 places and 12598 transitions -- unavailable for open access.

\subsection{PTN models of TMN and SNN}

\begin{figure}[!t]
\begin{center}
\begin{subfigure}[h]{0.15\textwidth}\centering{{\includegraphics[width=0.9\textwidth]{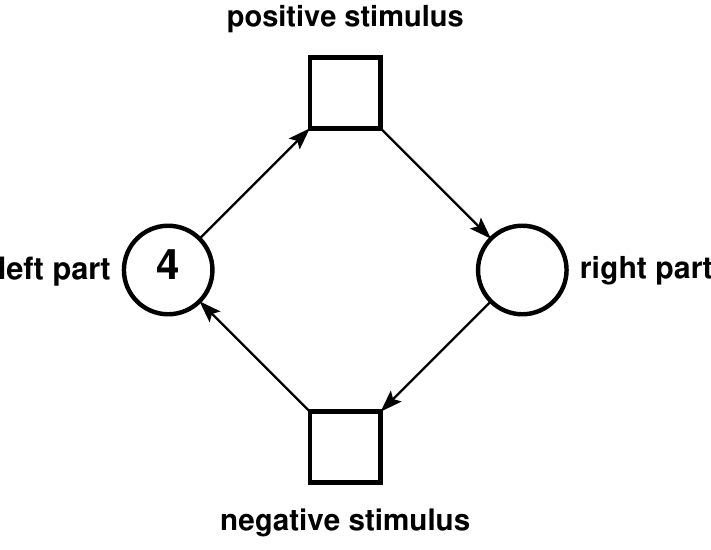}}} 
\caption{PTN model;}
\label{fig:ts-hsn}
\end{subfigure}
\begin{subfigure}[h]{0.3\textwidth}\centering{{\includegraphics[width=0.9\textwidth]{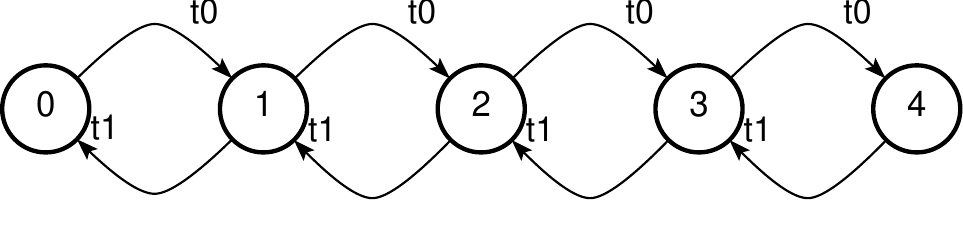}}} 
\caption{PTN state space as a Tsetlin automaton.}
\label{fig:ts-lsn}
\end{subfigure}
\caption{Scalable PTN encoding of Tsetlin automaton.}
\label{fig:ts-sca}
\end{center}
\end{figure}

Recently, Tsetlin machine based models for AI have found wide application motivated by the energy-efficiency of their hardware implementations based on asynchronous control. Since a binary-encoded representation seems the most efficient approach, the resulting PTNs represent 1-safe nets similar to those in \cite{alex-opaq}. Analyzing basic model segments of \cite{chan2}, we conclude that the general model is highly likely to be invariant to execution. Note that binary encoding restricts the model scaling and hampers application of the multiple firing strategy to yield an exponential speed-up with the growing magnitude of data. We acknowledge certain advantages when using an FPGA as the target device, implying that the model training and scaling are implemented by powerful cross-systems, presumably HPC clusters. However, its applicability to online training is limited. We offer a scalable parametric encoding of a Tsetlin machine by a PTN shown in Fig.~\ref{fig:ts-sca} applicable for acceleration by the transition multiple firing. 

Application of SNNs within the framework of so-called neuromorphic computing \cite{steve} seems the most attractive from the energy-saving point of view. Recent preliminary works \cite{arxiv} on modeling SNNs by PTNs have not yet reached the proof-of-concept level, exposing a rather straightforward general model and voluminous discussions. We observe application of timed PTNs as a prospective approach because the information within an SNN is encoded mostly with timed delays between spikes. A study on timed nets with multichannel transitions \cite{seqt} that includes special algebra, combining logical, arithmetical, and timed delay operations to specify the net transfer function represents a theoretical basis for modeling SNNs. However, the timed PTN approach requires application of specific simulation techniques \cite{seqt}, which is considered a prospective research direction.

\section{Implementation of simulators and benchmarks}\label{sec:ibench}

\noindent We implement simulators with the studied SWN rule and its approximations on MCPU and GPU using OpenMP \cite{openmp} and CUDA \cite{cuda}. We start with a reference conventional implementation, \textit{ptn\_sim}, that uses a single thread and has been applied for benchmarking the Linux kernel implementation of System V semaphores \cite{comp-sema}.

\subsection{Matrix with Condensed Columns}

As the basic data format for simulation, we are using MCC because it is GPU-friendly and its overhead from padding columns with zeroes does not increase the data size considerably compared to that of a column-wise list of nonzero values \cite{sparse}. We overview the MCC format as a process of transforming the PTN graph, represented by $(B,D)$. 

At first, we calculate $m_{\neq 0}$ as the maximal number of nonzero elements in columns over matrices $B$ and $D$. Then, we represent each matrix by a pair of matrices: $*v$ -- values of nonzero elements, possibly padded with zeroes; $*i$ -- indexes of nonzero elements, possibly padded with zeroes. To tell a zero index from padding, we suppose using the matrix of values $*v$ for this purpose. Thus, four matrices are created: $Bv$, $Bi$, $Dv$, and $Di$. Examples of transformations are shown in \cite{mcc}.

\subsection{Simulators of SWN}

Here we discuss how to enhance our simulators of SNs \cite{sn-ajima}, which fire one firing transition at a step, to fire the maximal firing transition set at a step (a linear approximation of the maximal set). Note that, the WN rule is obtained by replacing \textit{y[t]} with \textit{1} in recalculations of the next marking. 

\subsubsection{Conventional -- one thread}\label{sec:code1}

We will illustrate the basic stages of the simulator, \textit{ptn\_sim}, considered in Section~\ref{lab:sim-swn} with snippets of code for ASW2. We compute the firing multiplicity of arcs, \textit{af} (stage 1), and of transitions, \textit{y} (stage 2), as follows.

\begin{footnotesize}
\begin{verbatim}
#define arc_firing(pi,t) 
          (bv[pi][t]>0)? mu[bi[pi][t]] / bv[pi][t] :
          (bv[pi][t]<0)? 
            ((mu[bi[pi][t]]>0)? 0: MU_MAX): MU_MAX)
for(t=0; t<n; t++) {
  af=arc_firing(0,t);             
  for(pi=1; pi<mnz; pi++) af=min(af,arc_firing(pi,t));             
  y[t]=af;
}
\end{verbatim}
\end{footnotesize}

We use the macro \textit{arc\_firing} to compute the arc firing multiplicity, considering the maximal marking \textit{MU\_MAX} as a substitute for infinity in the expression (\ref{eq:cpt}), and compute the minimum on a transition's incoming arcs. Then we implement ASW2, adding transitions one by one with the following code that uses the next marking expression (\ref{eq:nxmu}) to implement stage 3 and partially stage 4, namely, decrementing the marking by the multiplicities of the transitions' outgoing arcs.

\begin{footnotesize}
\begin{verbatim}
rollback=0;
for(t=0; t<n; t++) {
  if(y[t]>0) {
    tt=t;
    for(pi=0; pi<mnz; pi++) {
      if(bv[pi][t]>0) mu[bi[pi][t]]-=y[t]*bv[pi][t];
      if(mu[bi[pi][t]] < 0 ) {
        rollback=1; pii=pi; break;
    } }
    if(rollback){
      for(pi=pii; pi>=0; pi++)
        if(bv[pi][t]>0) 
          mu[bi[pi][t]]+=y[t]*bv[pi][t];
      break;
} } }       
\end{verbatim}
\end{footnotesize}

We keep adding fireable transitions until a negative marking is obtained to break the loop on the place index \textit{pi}. In case of rollback, we recover the marking of the processed places for the last processed transition and break the loop on the transition number \textit{t}; the current transition number is stored in \textit{tt}. Finally, we proceed with computing the next marking, adding values for the outgoing arcs of firing transitions, which partially implements stage 4, namely, incrementing the marking by the multiplicities of the transitions' outgoing arcs.

\begin{footnotesize}
\begin{verbatim}
for(t=tt-rollback; t>=0; t--) {
  if(y[t]>0) {
    for(pi=0; pi<M; pi++) {
      if(dv[pi][t]>0) mu[di[pi][t]]+=y[t]*dv[pi][t];
} } }
\end{verbatim}
\end{footnotesize}

Note that we process fireable transitions starting from the beginning (according to the transition enumeration) at each step, which results in a quite ``unfair'' transition choice. If required, a simple amendment to the process brings in a certain randomness based on the ideas of open hashing \cite{ullman} for processing the overflow chains. We generate a couple of random numbers $r_1$ and $r_2$, the latter being mutually prime with respect to $n$, and use them for computing the current transition number, counting in the loop the number of processed transitions $tn$ as follows. 

\begin{footnotesize}
\begin{verbatim}
t=r1;
for(tn=0; tn<n; tn++) {
  // operators
  t=(t+r2)%n;
}
\end{verbatim}
\end{footnotesize}

Thus, we obtain $O(n \cdot m_{\neq 0})$ for the first code snippet, $O(h \cdot m_{\neq 0})$ for the second code snippet, and $O(h \cdot m_{\neq 0})$ for the third one, which yields the total time complexity of $O(n \cdot m_{\neq 0})$. Note that within the code, we specify $m_{\neq 0}$ as \textit{mnz} (as derived from ``non-zero''). 

\subsubsection{Using OpenMP}

The corresponding simulator is called \textit{ptn\_sim\_omp}. The basic facility to speed up simulation on MCPU with OpenMP \cite{openmp} is the parallel implementation of loops when there are no dependencies between the loop passages. The most robust pattern for nested loops is the following, demonstrated on the code of stages 1 and 2.

\begin{footnotesize}
\begin{verbatim}
#pragma omp parallel for
for(t=0; t<n; t++) {
  af=arc_firing(0,t);   
  #pragma omp simd reduction(min:af)
  #pragma unroll             
  for(pi=1; pi<mnz; pi++) af=min(af,arc_firing(pi,t));             
  y[t]=af;
}
\end{verbatim}
\end{footnotesize}

Thus, we parallelize the outer loop on transitions, and then we use SIMD for unrolling the outer loop, applying the reduction of minimum. Benchmarks show that for small values of $mnz$, just unrolling the loop (without SIMD) works faster. 

Note that there are scarce opportunities for parallel implementation of the firing transition set formation because it is essentially sequential. We could parallelize the inner loop, but it can complete with a break, which is not OpenMP-friendly. The only speed-up is possible for the rollback loop, which is inessential, and the nested loop of the next marking calculation that adds multiplicities of the transitions' outgoing arcs. Thus, even having the number of threads not less than $n$, we obtain $O(log(m_{\neq 0}) + h \cdot m_{\neq 0}) \leq O(log(m_{\neq 0}) + n \cdot m_{\neq 0})\approx O(n \cdot m_{\neq 0})$. The sequential transition choice represents a bottleneck that makes the asymptotic evaluations of time complexity indicate no considerable benefits from applying OpenMP. However, actual benchmarks reveal certain advantages, which are difficult to evaluate because of the reduction in the total number of PTN steps. Indeed, firing $h$ transitions at a step, we reduce the number of steps by a factor of $h$. The benefits of the sequential transition lookup at a step outbalance those of sequential steps with firing a single transition because we do not recalculate the transition firing multiplicities.  

\subsubsection{Using GPU}

The corresponding simulator is called \textit{ptn\_sim\_gpu}. For implementation on NVIDIA GPUs in CUDA \cite{cuda}, we choose the biggest possible matrix of threads, which means $m_{\neq 0} \times n$, to compute the firing multiplicities of arcs in $O(1)$ and reduce them on transitions in $O(log(m_{\neq 0}))$. We use a one-dimensional GPU block on the matrix rows because for real-life benchmarks we have rather modest values of $m_{\neq 0}$ that do not exceed the block size limitation (1024 or 2048); also we use a one-dimensional grid. Basic patterns of code have been studied in \cite{sn-ajima}; the complete code is put on GitHub \cite{daze-github}.

The obtained code snippet for stages 1 and 2 using cooperative groups for global synchronization follows.

\begin{footnotesize}
\begin{verbatim}
int t = blockIdx.x;
int pi = threadIdx.x;
int step;
y[pi][t] = arc_firing(pi,t);
grid.sync();
for( step=1; step<mnz; step*=2 ) {
  if(pi%(step*2)==0) {
	if( pi+step<mnz ) y[pi][t] = 
	  min( y[pi][t], y[pi+step][t] );
  }
  __syncthreads();
}
\end{verbatim}
\end{footnotesize} 

Here we show a simple interleaving variant for the reduction of minimum, which is more sophisticated and efficient within the GitHub code \cite{daze-github}.

It is difficult to avoid the bottleneck of using a single thread for the sequential formation of the firing transition set at a step because we check each marking with a possible break of the loop for rollback. We can parallelize only the inner loop on $pi$, though we need a reduction on minimum to find the presence of a negative marking. Thus, we could obtain $O(h \cdot log(m_{\neq 0}))$ instead of $O(h \cdot m_{\neq 0})$, which is rather modest because of the comparatively small value of $m_{\neq 0}$ in the majority of benchmarks. 

For the purpose of global synchronization, we use 3 kernels, corresponding to the snippets of code studied in subsection~\ref{sec:code1}. Applying cooperative groups \cite{cuda} enhances performance by using a single kernel, though it affects the scalability, in complete correspondence with \cite{sn-ajima}.

\subsection{Analysis of benchmarks}

Interested in benchmarks with a big number of fireable transitions at a step, we chose the matrix multiplication net, \textit{MatrMul} \cite{sn-ide-vm}, and composed a generator for an array of parallel multiplications, \textit{ConcMul}, graphically arranged as a matrix for convenience of work. We developed a new version of the NDRtoSN tool to export the net in MCC format from Tina. For the matrix multiplication \cite{sn-ide-vm}, we apply the following toolchain: (1) a generator of HSN, (2) a compiler-linker of HSN, (3) the converter LSNtoMCC. 

\begin{table}
\begin{center}
\caption{Table of selected benchmarks.}\label{tab:bench}
\label{tab1}
\begin{tabular}{| c | r | r | r | r | r | r |}
\hline
\textbf{Rule} & \textbf{Time, s.} & \textbf{Speed-up} & \textbf{Steps} & \textbf{Avr.~trs.} & \textbf{Avr.~cpy.} \\
\hline
\multicolumn{6}{| c |}{\textit{MatrMul-5-4: matrices $5 \times 5$ with data of 4 bits}}\\
\hline
P & 11.171 & \textbf{1.0} & 151929 & 1.0 & 1.0 \\
W & 0.946 & \textbf{11.812} & 7447 & 20.401 &	20.401 \\
S & 1.056 & \textbf{10.582} & 9427 & 1.0 & 16.116 \\
SW & 0.048 & \textbf{231.654} & 371 & 25.410 & 409.512 \\
\hline
\multicolumn{6}{| c |}{\textit{MatrMul-5-8: matrices $5 \times 5$ with data of 8 bits}}\\
\hline
P & 2557.546 & \textbf{1.0} & 34155721 & 1.0 & 1.0 \\
W & 190.984 & \textbf{13.391} & 2361172 & 14.466 & 14.466 \\
S & 8.156 & \textbf{313.578} & 103427 & 1.0 & 330.240 \\
SW & 0.448 & \textbf{5714.407} & 4531 & 22.827 & 7538.230 \\
\hline
\multicolumn{6}{| c |}{\textit{MatrMul-9-4: matrices $9 \times 9$ with data of 4 bits}}\\
\hline
P & 1836.754 & \textbf{1.0} & 1386928 & 1.000000 & 1.000000 \\
W & 42.080 & \textbf{43.650} & 29284 & 47.361 & 47.361 \\
S & 69.691 & \textbf{26.355609} & 51599 & 1.0 & 26.879 \\
SW & 1.212 & \textbf{1515.426} & 673 & 76.670 & 2060.814 \\
\hline 
\end{tabular}
\end{center}
\end{table}

We generate benchmark nets using two parameters, $M$ -- the matrix size, and $bits$ -- the number of bits of the source data. The parameter $M$ actually defines the number of parallel processes; for \textit{ConcMul}, we have $M^2$ parallel processes; for \textit{MatrMul} -- up to $M^3$. This parameter targets the maximal firing strategy to reveal its advantages by obtaining a speed-up proportional to the number of concurrent processes. Note that, for \textit{MatrMul}, it is variable during the process of computations. Actually, we have a matrix of scalar products corresponding to rows and columns of the source matrices. When multiplying components of vectors, we have $M^3$ parallel multiplications. Then, summing them up sequentially, we have $M^2$ parallel additions. In this benchmark, we do not use reduction or special algorithms of fast matrix multiplication. The parameter $bits$ corresponds to the data size. This parameter targets the multiple firing strategy to reveal its advantage by obtaining a speed-up proportional to the exponent of the data size. 

\begin{figure}[!t]
\begin{center}
\begin{subfigure}[h]{0.24\textwidth}\centering{{\includegraphics[width=0.9\textwidth]{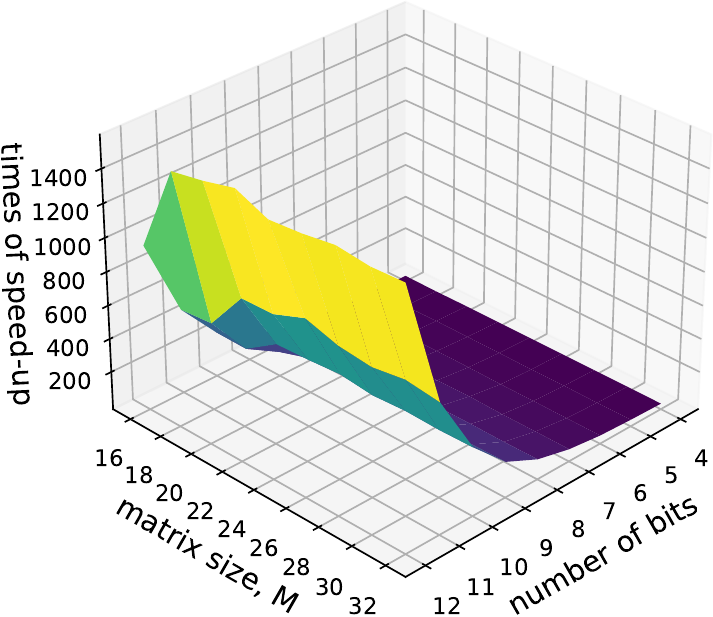}}} 
\caption{\scriptsize{SWN vs WN for ConcMul;}}
\label{fig:bm-cm-wn}
\end{subfigure}
\begin{subfigure}[h]{0.24\textwidth}\centering{{\includegraphics[width=0.9\textwidth]{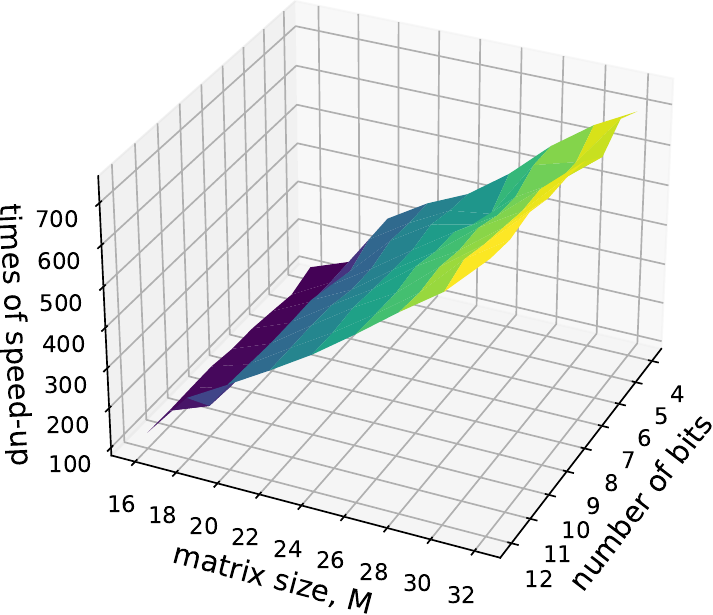}}} 
\caption{\scriptsize{SWN vs SN on ConcMul;}}
\label{fig:bm-cm-sn}
\end{subfigure}
\begin{subfigure}[h]{0.24\textwidth}\centering{{\includegraphics[width=0.9\textwidth]{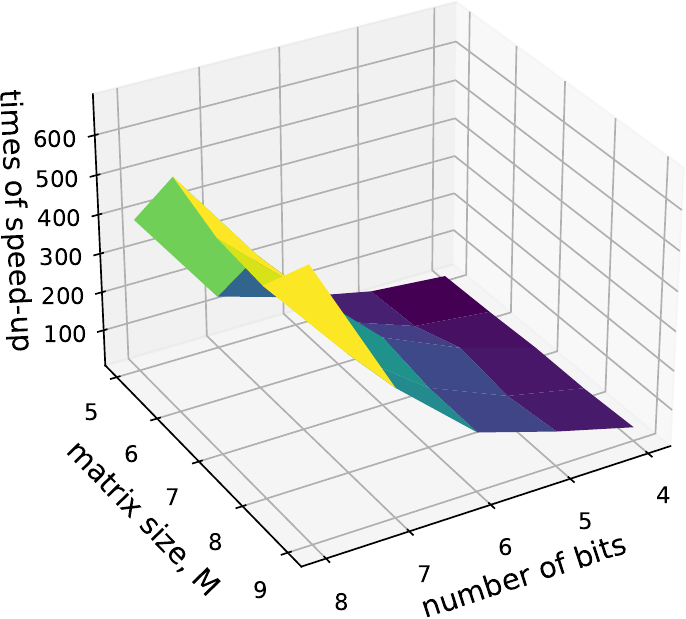}}} 
\caption{\scriptsize{SWN vs WN for MatrMul;}}
\label{fig:bm-mm-wn}
\end{subfigure}
\begin{subfigure}[h]{0.24\textwidth}\centering{{\includegraphics[width=0.9\textwidth]{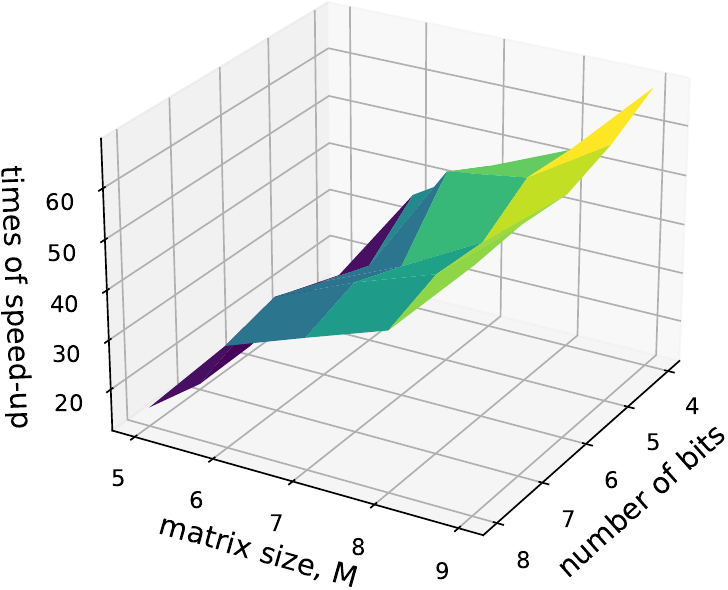}}} 
\caption{\scriptsize{SWN vs SN for MatrMul.}}
\label{fig:bm-mm-sn}
\end{subfigure}
\caption{Benchmarks of conventional (one thread) simulator for ConcMul, (a) and (b), and MatrMul, (c) and (d).}
\label{fig:bm-3d}
\end{center}
\end{figure}

We were using a desktop with an AMD Ryzen 7 6800H processor (8 cores, 16 threads), 32~GiB of RAM, running under Linux Ubuntu 24.04~LTS. Before running benchmarks, we were warming up the processor to ensure that its current frequency was about 4.8 GHz. Table~\ref{tab:bench} specifies selected benchmarks in detail, which allows us to compare all the considered rules and grasp their peculiarities. For instance, SWN compared to PN yields a speed-up of a few thousand, which is rather difficult to represent with a graph including other rules. The columns with the average number of transitions fired at a step (abbreviated as ``avr. trs.'') and the average number of transition copies fired at a step (abbreviated as ``avr. cpy.'') facilitate understanding that the total number of steps multiplied by the average number of copies represents an approximate invariant (influenced by the algorithms' design). 

We are focused on comparing our simulators using SN, WN, and SWN, and two basic algorithms for the maximal firing transition set choice implemented for SWN/WN -- AL and ALx. Besides, we compiled our benchmark nets into Linux applications \cite{ptn-sem} and ran them on System V semaphores \cite{svs} to compare with WN. We exclude PNs from the benchmark analysis based on estimates obtained for separate models; for \textit{MatrMul} with $M=7$ and $bits=4$, they exhibit a slowdown by a factor of about 20 compared to SNs and by a factor of about one thousand compared to SWNs; for bigger nets, obtaining benchmarks in a reasonable time looks infeasible. In Fig.~\ref{fig:bm-3d}, we illustrate both dependencies, on \textit{M} and \textit{bits}, using a 3D plot. For this plot, to avoid misleading effects, we were not using smoothing techniques, like splines; that is why the graph looks rather rough. More irregularities appear for small values of $M$, which indicates a certain influence of the system environment. 

We observe that the speed-up with respect to the matrix size is quadratic in $M$, while the speed-up speed-up with respect to the number of bits, $bits$, is exponential for WN; note that the quadratic and exponential shapes are not pronounced due to the different scales of axes. For SN, we do not gain speed-up on $bits$ because this possibility has already been employed with the multiple firing of transitions. The speed-up magnitude reaches 1400 times when comparing SWN with WN and 700 times when comparing SWN with SN. Note that the \textit{ConcMul} benchmark is rather straightforward, just running $M^2$ parallel processes, while the \textit{MartMul} benchmark combines data from two given matrices; that is why the speed-up obtained for \textit{MartMul} is more moderate -- up to 600 and 60 times, respectively. Besides, we were using a wider range of $bits$ for \textit{ConcMul}, and the parameter $M$ has a rather different meaning within each of the two benchmarks. 

\begin{figure}[!t]
\begin{center}
\begin{subfigure}[h]{0.24\textwidth}\centering{{\includegraphics[width=0.9\textwidth]{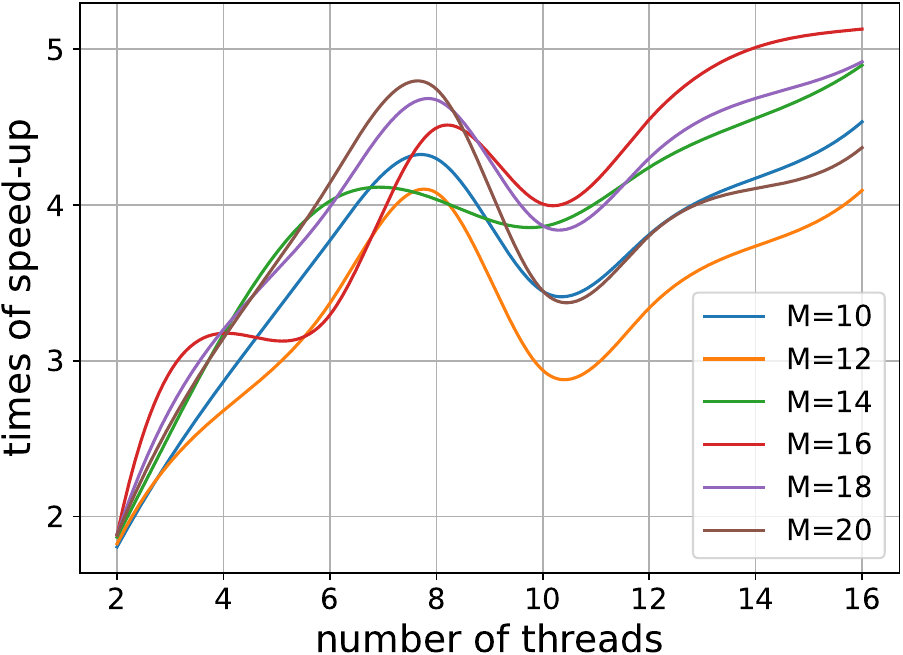}}} 
\caption{\scriptsize{Speed-up on MCPU;}}
\label{fig:bm-mcpu}
\end{subfigure}
\begin{subfigure}[h]{0.24\textwidth}\centering{{\includegraphics[width=0.9\textwidth]{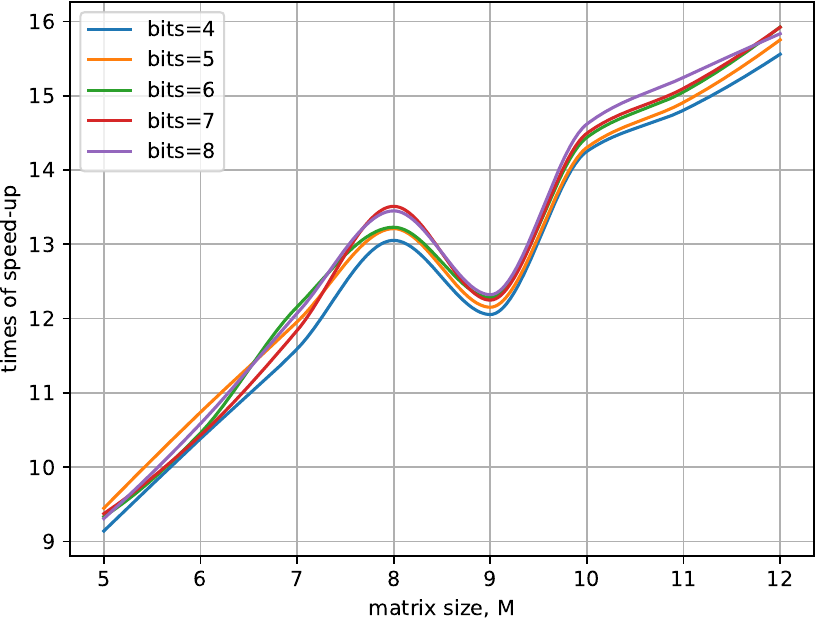}}} 
\caption{\scriptsize{Speed-up on GPU.}}
\label{fig:bm-gpu}
\end{subfigure}
\caption{Benchmarks of massively parallel simulators on MCPU (a) and GPU (b) for MatrMul. MCPU benchmark shows speed-up dependency on the number of threads. GPU benchmark shows speed-up for the maximal available number of threads compared to 1 GPU thread.}
\label{fig:bm-mcpu-gpu}
\end{center}
\end{figure}

We implemented a series of comparative benchmarks, which are illustrated in Fig.~\ref{fig:bm-mcpu}, for simulators implemented on MCPU (Fig.~\ref{fig:bm-mcpu}) and GPU (Fig.~\ref{fig:bm-gpu}). Because slower rules have not been considered for these benchmarks, while focusing on SWN, we doubled the matrix size range, reducing considerably the system environment influence. For MCPU, Fig.~\ref{fig:bm-mcpu} indicates a local peak for $th=8$, which corresponds to the number of cores; then the speed-up grows higher for $th=16$ -- the recommended number of threads; a speed up of 4-5 times has been obtained. For GPU, Fig.~\ref{fig:bm-gpu}, we compared a single-thread GPU simulator with a multi-thread GPU simulator, using separate kernels for global synchronization, taking into consideration the limited scalability of cooperative group global synchronization mentioned in \cite{sn-gpu-vm}. Using a GPU results in an additional speed-up of about 2–3 times compared to MCPU, taking into consideration the slower performance of a single GPU thread (5–10 times slower on integer arithmetic). A local performance fall for the matrix size $M=9$ is caused by the peculiarities of GPU streaming multiprocessor allocation in CUDA. Based on the benchmark, we conclude that using a massively parallel device does not bring much benefit, which is explained by the sequential procedure of the firing set composition at a step.  That makes the performance of SWN and SN comparable. As preliminarily presented at Durham HPC Days, 2025, the clan composition technique \cite{dio-icl} has good potential to resolve this issue. 

For PTNs that  specify computations, we do not have conflicts; the alternative choice is always controlled. Because of this property, the number of steps for algorithms AL and ALx coincideS for a definite rule, W or SW. The corresponding benchmarks vary within the range caused by the operational environment state change (up to 5\%). Note that the dynamically varying (floating) frequency of modern CPUs amplifies this kind of influence. 

Running a series of models with deadlocks, designed for a wide range of application domains, from the Model Checking Contest \cite{mcc} repository, we found an additional advantage of the SW rule, also confirmed in \cite{ptn-sem} when studying greedy semaphores with wait-for-all semantics (based on the SW strategy). It finds deadlocks much faster than state-space and free run techniques using the Petri rule. Among the Hypertorus Communication Grid models, generated for a given number of dimensions and size, we consider the \textit{ht\_d5k3p2b10} \cite{mcc} model (5 dimensions, size 3, 2 packets in each buffer, buffer capacity of 10 packets). For this model, \textit{ptn\_sim} finds a deadlock in approximately 7~s with an average number of firing transitions at a step of about 985, while the conventional technique requires hours. A comprehensive study of this effect is considered a future research direction.

\section{Conclusions}

\noindent We have introduced a concept of PTN invariance with respect to their execution and specified the optimal simulation task. Combining the maximal and multiple transition firing strategies in the Sleptsov-Salwicki rule yields a breakthrough in the simulation performance confirmed by comprehensive benchmarks. Robust procedures for the composition of the firing transition multiset at a step have been established. 

Fast PTN simulation algorithms have been developed and implemented on MCPUs and GPUs, yielding a considerable speed-up of computations, linear in the number of concurrent components and exponential in the source data size measured in bits. For the matrix multiplication benchmark, a total speed-up of about 3000 times has been obtained on an MCPU. 

The applicability of the approach to PTN concurrent programs and models of neural networks for machine learning has been established and confirmed by benchmarks. As a future research direction, a comprehensive investigation of the considerable speed-up of the deadlock search process with the Sleptsov-Salwicki strategy is considered.

\bibliographystyle{IEEEtran}

\bibliography{maxmul_ieee_bib.bib}

\end{document}